\documentclass[11pt,letterpaper]{article}

\usepackage[margin=1in]{geometry}
\usepackage{authblk}
\usepackage[T1]{fontenc}
\usepackage{lmodern}
\usepackage{microtype}

\usepackage{amsmath,amsfonts}
\usepackage{amsthm}

\usepackage{graphicx}
\usepackage{psfrag,epsf}
\usepackage{xcolor}
\usepackage{subfig}
\usepackage{tikz}
\usetikzlibrary{positioning,calc,fit,arrows.meta}

\usepackage{tabularx}
\usepackage{array}
\usepackage{multirow}
\usepackage{longtable}
\usepackage{booktabs}
\usepackage{makecell}
\usepackage{adjustbox}

\usepackage{algorithm}
\usepackage{algpseudocode}
\usepackage{enumerate}

\usepackage[authoryear,square]{natbib}
\usepackage{url}
\usepackage{xurl}
\usepackage[hidelinks]{hyperref}

\title{Covariate-informed multiple testing via the conditional local false discovery rate with applications to microbiome data}

\author[1,2]{Ziyi Wang}
\author[3]{Satabdi Saha}
\author[4]{Christine B. Peterson}
\author[5,*]{Yushu Shi}

\affil[1]{Department of Biostatistics,
The University of Texas MD Anderson Cancer Center,
Houston, TX 77030, USA}

\affil[2]{Department of Biostatistics and Data Science,
The University of Texas Health Science Center at Houston,
Houston, TX 77030, USA}

\affil[3]{Department of Biostatistics,
University at Buffalo,
The State University of New York,
Buffalo, NY 14214, USA}

\affil[4]{Department of Statistics,
Rice University,
Houston, TX 77005, USA}

\affil[5]{Department of Population Health Sciences,
Weill Cornell Medical College,
New York, NY 10065, USA}

\affil[*]{Corresponding author.
\href{mailto:yus4011@med.cornell.edu}{yus4011@med.cornell.edu}}

\date{}

\begin{document}

\maketitle

\begin{abstract}

\noindent
\textbf{Motivation:}
High-dimensional microbiome studies often provide rich biological or context information beyond individual association statistics. Auxiliary covariates can increase power in multiple testing, yet leveraging them for feature selection remains challenging when their relationships with one another and with the test statistics are complex.\\
\textbf{Results:}
We developed \textbf{chai}, a covariate-informed multiple-testing framework based on the conditional local false discovery rate. By modeling the joint distribution of $z$-statistics and auxiliary covariates using Gaussian mixtures, \textbf{chai} flexibly captures nonlinear associations without requiring a prespecified regression relationship between the covariates and test statistics. Simulations demonstrate improved power with controlled false discovery proportions.
Applications to two metagenomic datasets illustrate how metabolite and functional pathway information can be integrated to prioritize microbiome feature discoveries.\\
\textbf{Availability and Implementation:}
The \texttt{chai} R package and reproducible analysis code are available at \url{https://github.com/ziyiwang726/chai}.\\
\textbf{Contact:}
\href{mailto:yus4011@med.cornell.edu}{yus4011@med.cornell.edu}\\
\textbf{Supplementary information:}
Supplementary materials accompany this preprint.

\end{abstract}


\section{Introduction}
\label{sec:intro}
The human microbiome has emerged as a key factor shaping health and disease, positioning it as a potential biomarker of physiological and pathological states. Differential abundance analysis serves this goal by identifying features whose abundances differ across clinical or biological conditions. However, testing hundreds to thousands of microbial features simultaneously makes it challenging to detect true associations while controlling the false discovery rate (FDR), the expected proportion of false discoveries among all discoveries.

Classical multiple-testing methods, such as the Benjamini--\allowbreak Hochberg (BH) procedure \citep{BH1995} and the local false discovery rate method \citep{EfroTibs01}, rely on $p$-values or test statistics. However, feature abundance, biological annotations, and prior evidence may provide additional information that helps distinguish null from non-null hypotheses. This has motivated the development of multiple-testing procedures that incorporate auxiliary covariates to improve power while controlling the FDR. Incorporating such auxiliary information can be particularly advantageous in microbiome differential abundance analysis, where microbial taxa can be functionally linked to metagenomic features, such as pathways and gene families, and to other omics data, such as metabolite profiles and host gene expression.

Several covariate-assisted multiple-testing procedures have been developed to incorporate feature-level auxiliary information. Representative $p$-value-based approaches include Independent Hypothesis Weighting (IHW) \citep{ignatiadis2016}, OrderShapeEM \citep{cao2022optimal}, and Adaptive $p$-value Thresholding (AdaPT) \citep{lei2018adapt}. IHW uses a univariate covariate to learn hypothesis weights, and OrderShapeEM assumes a monotone relationship between the covariate and the probability of being null. AdaPT learns covariate-dependent rejection thresholds through an interactive procedure that partially masks p-values, allowing the rejection threshold to adapt to auxiliary covariates while limiting access to the full p-value information during threshold selection. 

Compared with $p$-value-based approaches that risk effect direction loss, signed $z$-statistic-based methods handle effect direction more naturally. Among these, the methods most comparable to our proposed approach are AdaPT-GMM$_g$ \citep{chao2021adapt} and FDR regression \citep[FDRreg;][]{scott2015false}. 
AdaPT-GMM$_g$ extends AdaPT by modeling signed $z$-statistics with a covariate-dependent Gaussian mixture. It selects features by adaptively updating the rejection threshold, using the number of selected features in the (scaled) mirrored region to estimate the number of false discoveries among the rejections.
FDRreg performs selection via conditional local false discovery rates (clfdr) by letting the prior probability of being non-null depend on covariates through a logistic regression, while assuming the distribution of the test statistic under the alternative is invariant to the auxiliary covariates. 

Despite these advances, existing procedures often restrict how auxiliary covariates influence the distribution of test statistics, limiting their ability to capture complex, non-linear relationships between test statistics and multivariate auxiliary information. (See a summarization in Supplementary Table~S4) These considerations motivate a more flexible modeling framework that can incorporate such complex relationships without requiring a prespecified functional form. 

We therefore propose \textbf{chai}, Conditional Hypothesis testing using Auxiliary Information, a framework that relies on the conditional densities of the signed $z$-statistics given the covariate information.
Through leveraging Gaussian mixtures, \textbf{chai} strikes a balance between modeling flexibility, simplicity, and computational tractability.
We evaluated \textbf{chai} through simulation studies and two microbiome applications that integrate distinct sources of biological side information: metabolic profiles in a gastrectomy study and pathway-derived representations in a schizophrenia study.

\section{Methods}
\label{sec:Methods}
In this section, we formalize the statistical problem of interest and introduce our proposed approach \textbf{chai}.

\subsection{The false discovery rate and local false discovery rate}
We assume $m$ hypotheses are being tested, $i = 1, \ldots, m$, where $z_i$ represents the test statistic for hypothesis $H_i.$
The false discovery rate (FDR) is defined as the expected false discovery proportion (FDP). More formally,
\[
\mathrm{FDP} = \frac{V}{ \max(R,1)},\quad \mathrm{FDR} = \mathbb{E}(\mathrm{FDP}),
\]
where $V$ is the number of false discoveries (incorrectly rejected true null hypotheses) and $R$ is the total number of discoveries. 

In contrast to procedures based on global FDR, the local false discovery rate \cite[lfdr, ][]{efron2007size, efron2008microarrays} provides the posterior probability that a hypothesis $H$ is null given its test statistic $z$:
\begin{align}
\text{lfdr}(z) &= \text{Pr}(H \text{ is null}|z)= \frac{\pi_0 f_0(z)} {f(z)}, \label{efron_lfdr}
\end{align} 
where $\pi_0$ denotes the prior probability that a hypothesis is null, and $f_0(z)$ represents the corresponding density of the test statistic under the null. Let $f_1(z)$ denote the density of the test statistic under the alternative; the marginal density of the observed statistic is then given by 
\begin{equation}
    f(z) = \pi_0 f_0(z) + (1-\pi_0) f_1(z).
    \label{eq:decompose}
\end{equation}

Estimating the lfdr necessitates estimating $\pi_0$, $f_0(z)$, and $f(z)$. 
A natural assumption is that the theoretical null distribution $f_0(z)$ corresponds to $\mathcal{N}(0,1)$

\subsection{Proposed approach}

\begin{figure}[h!]
  \centering
  \includegraphics[width=1\linewidth]{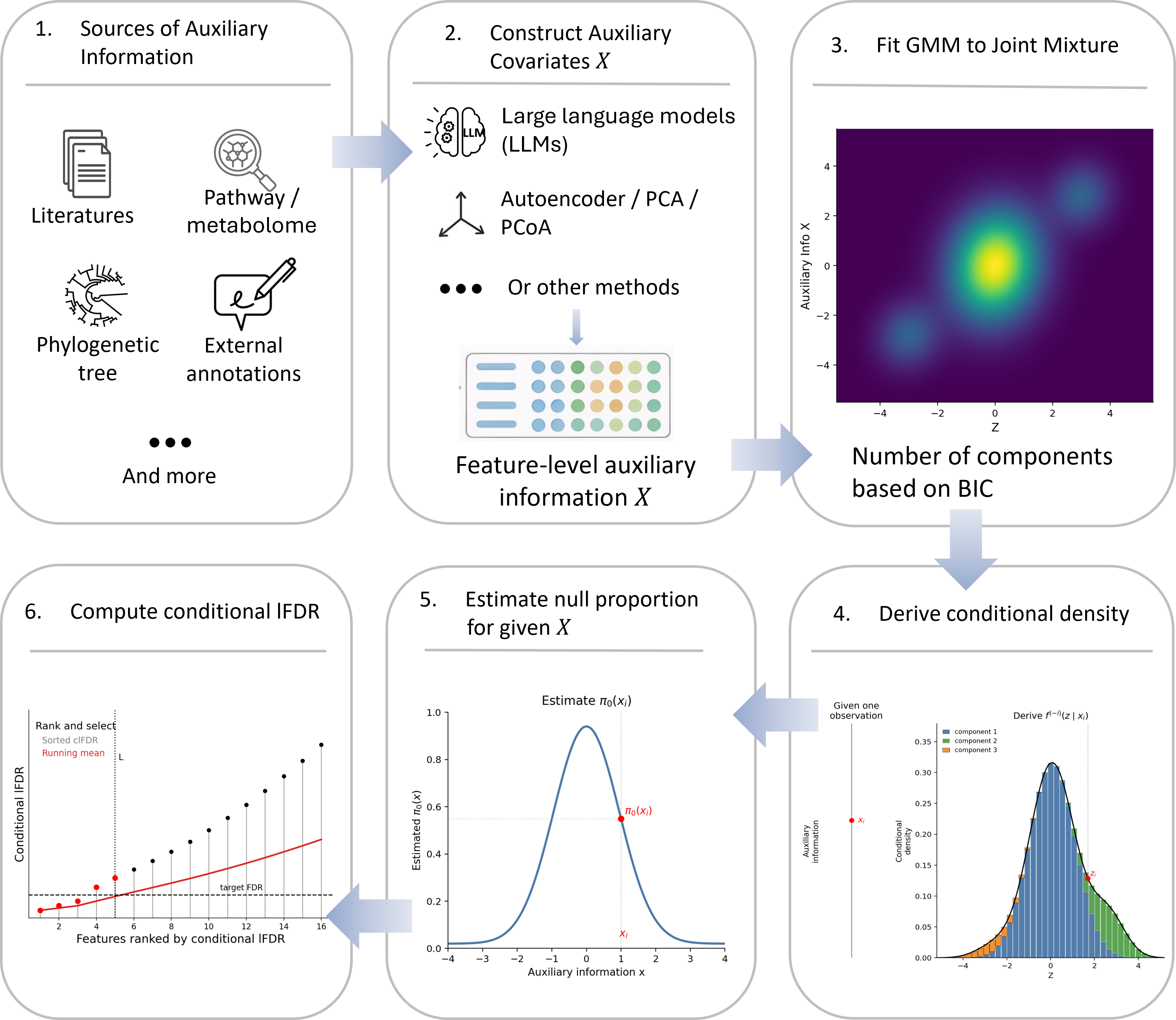} 
  \vspace{-0.8em}
  \caption{Overview of the proposed \textbf{chai} workflow.}
  \label{fig:overview}
\end{figure}

We propose a conditional local FDR estimation framework that incorporates multiple, potentially correlated sources of auxiliary information to improve power in multiple testing with FDR control. Figure \ref{fig:overview} presents an overview of \textbf{chai}. A detailed description of each step is provided in the following subsections. 

\subsubsection{Conditional lfdr adjusting for auxiliary information}

Given a vector of test statistics $\boldsymbol{z} \in \mathbb{R}^m$ and corresponding auxiliary information $\mathbf{X} \in \mathbb{R}^{m \times {d_x}},$ we introduce the conditional lfdr. It is worth noting that $\mathbf{X}$ is not the design matrix directly used to compute the test statistics $\boldsymbol{z}$ in a regression model. Rather, $\mathbf{X}$ represents auxiliary information used to rank or prioritize hypotheses.
Following \citet{FerkFrig08}, we define the posterior probability that a hypothesis is null given its test statistic $z$ and the vector of auxiliary covariates $\boldsymbol{x}:$

$$
\text{clfdr}(z|\boldsymbol{x})=\text{Pr}(H \text{ is null}|z,\boldsymbol{x}) = \frac{\pi_{0}(\boldsymbol{x}) f_0(z)}{f(z | \boldsymbol{x})}, 
$$

where $f(z | \boldsymbol{x})$ is the conditional density of the test statistics given the side information. Here, we assume that the side information does not affect the distribution of the null distribution $f_0(z)$. This conditional-independence assumption is standard in covariate-assisted FDR methodology and is also adopted by IHW \citep{ignatiadis2016}, AdaPT \citep{lei2018adapt}, and FDRreg \citep{scott2015false}.

The key innovations of our method lie in how we estimate the density $f(z|\boldsymbol{x})$ and the prior probability $\pi_0(\mathbf{x})$. At a high level,
to estimate $f(z | \boldsymbol{x})$, we utilize a flexible and computationally efficient approach: we first estimate the joint density of $z$ and $\boldsymbol{x}$ using a Gaussian mixture model, then rely on analytical properties of the multivariate normal distribution to obtain estimates of the conditional density for each component. To reduce the influence of individual observations on their own conditional density estimates, we employ an approximate leave-one-out strategy that avoids repeatedly fitting the mixture model. 
Finally, we estimate the covariate-dependent null proportion for each hypothesis using a simple simulation approach. We describe our method in more detail in the remainder of this section.

\subsubsection{Approximate Leave-one-out method for density estimation}
To estimate the conditional density $\widehat f(z|\boldsymbol{x})$, we begin by estimating the joint distribution $\widehat f(z, \boldsymbol{x})$ of the test statistics $z$ and covariate values $\boldsymbol{x}$.
We model this joint distribution as a finite Gaussian mixture with $K$ components:
\[
\widehat{f}(z, \boldsymbol{x}) = \sum_{k=1}^{K} \widehat{\pi}_k \, \mathcal{N}_{d} \left( \begin{bmatrix} z \\ \boldsymbol{x} \end{bmatrix}; \widehat{\boldsymbol{\mu}}_k, \widehat{\boldsymbol{\Sigma}}_k \right),
\]
where $\widehat{\pi}_k$ is the mixing proportion for the $k$th component, $d={d_x} + 1$ is the dimension of the multivariate normal mixture components, and $\widehat{\boldsymbol{\mu}}_k$ and $\widehat{\boldsymbol{\Sigma}}_k$ are its mean vector and covariance matrix for the $k$th multivariate normal mixture component. This formulation captures the potentially complex relationship between $z$ and the side information $\boldsymbol{x}$ by allowing a unique correlation structure between $z$ and $\boldsymbol{x}$ within each component.

We fit the Gaussian mixture model (GMM) to the joint distribution of $(z, \boldsymbol{x})$ using the EM algorithm \citep{dempster1977maximum}, as implemented in the \texttt{mclust} R package \citep{mclust}, and select the number of components $K$ by BIC \citep{bic,scrucca2023model}. Let $\gamma_{ik}$ denote the posterior
probability that hypothesis $i$ belongs to component $k$.

Using the same observation $(z_i,\boldsymbol{x}_i)$ both to estimate and evaluate $\widehat f(z_i|\boldsymbol{x}_i)$ may inflate the estimated conditional density and consequently bias the estimated
clfdr. To mitigate this potential bias, we employ an approximate leave-one-out (LOO) procedure that excludes the $i$th observation when updating the mixture parameter estimates. Compared with a full LOO, this approach avoids repeatedly refitting the GMM for each hypothesis, thereby largely reducing computational cost. 
Specifically, using the observations $j\neq i$, we estimate
\begin{align*}
\widehat{\pi}_k^{(-i)}
&=
\frac{1}{m-1}\sum_{j\neq i}\gamma_{jk},
\\
\widehat{\mu}_{z,k}^{(-i)}
&=
\frac{\sum_{j\neq i}\gamma_{jk}z_j}
{\sum_{j\neq i}\gamma_{jk}},
&
\widehat{\boldsymbol{\mu}}_{\boldsymbol{x},k}^{(-i)}
&=
\frac{\sum_{j\neq i}\gamma_{jk}\boldsymbol{x}_j}
{\sum_{j\neq i}\gamma_{jk}},
\end{align*}
together with the corresponding weighted covariance matrix $\widehat{\boldsymbol{\Sigma}}_k^{(-i)}$. Its detailed construction is provided in Supplementary Section~S1.
Partition the approximate LOO covariance matrix according to
$(z,\boldsymbol{x})$ as
\[
\widehat{\boldsymbol{\Sigma}}_{k}^{(-i)}
=
\begin{pmatrix}
\big(\widehat{\sigma}_{z,k}^{(-i)}\big)^2
&
\boldsymbol{\widehat{\Sigma}}_{z\boldsymbol{x},k}^{(-i)}
\\
\widehat{\boldsymbol{\Sigma}}_{\boldsymbol{x}z,k}^{(-i)}
&
\widehat{\boldsymbol{\Sigma}}_{\boldsymbol{xx},k}^{(-i)}
\end{pmatrix}.
\]
The covariate-dependent mixture weight for component $k$ is then
\begin{equation}
\widehat{w}_{i,k}
=
\frac{
\widehat{\pi}_k^{(-i)}
\mathcal{N}_{d_x}
\big(
\boldsymbol{x}_i;
\widehat{\boldsymbol{\mu}}_{\boldsymbol{x},k}^{(-i)},
\widehat{\boldsymbol{\Sigma}}_{\boldsymbol{xx},k}^{(-i)}
\big)
}{
\sum_{j=1}^{K}
\widehat{\pi}_j^{(-i)}
\mathcal{N}_{d_x}
\big(
\boldsymbol{x}_i;
\widehat{\boldsymbol{\mu}}_{\boldsymbol{x},j}^{(-i)},
\widehat{\boldsymbol{\Sigma}}_{\boldsymbol{xx},j}^{(-i)}
\big)
}.
\label{eq:mixture_weight}
\end{equation}
By the conditional distribution of a multivariate normal random
variable, the corresponding conditional mean and variance are
\begin{align}
\widehat{\mu}_{z|\boldsymbol{x},k}^{(-i)}
&=
\widehat{\mu}_{z,k}^{(-i)}
+
\widehat{\boldsymbol{\Sigma}}_{z\boldsymbol{x},k}^{(-i)}
\big(
\widehat{\boldsymbol{\Sigma}}_{\boldsymbol{xx},k}^{(-i)}
\big)^{-1}
\big(
\boldsymbol{x}_i
-
\widehat{\boldsymbol{\mu}}_{\boldsymbol{x},k}^{(-i)}
\big),
\label{eq:cond_mean}
\\
\big(
\widehat{\sigma}_{z|\boldsymbol{x},k}^{(-i)}
\big)^2
&=
\big(\widehat{\sigma}_{z,k}^{(-i)}\big)^2
-
\widehat{\boldsymbol{\Sigma}}_{z\boldsymbol{x},k}^{(-i)}
\big(
\widehat{\boldsymbol{\Sigma}}_{\boldsymbol{xx},k}^{(-i)}
\big)^{-1}
\widehat{\boldsymbol{\Sigma}}_{\boldsymbol{x}z,k}^{(-i)}.
\label{eq:cond_var}
\end{align}
Thus, the approximate LOO conditional density for hypothesis $i$ is a Gaussian
mixture with component weights $w_{i,k}$ and component-specific
conditional means and variances given above.

\subsubsection{Simulation-based null proportion estimation}
\label{sec:Pi0}
In this step, we estimate the prior probability of the null hypothesis for each hypothesis $i$.
For simplicity, here we assume the theoretical null density $\mathcal{N}(0,1). $ Alternatively, the null distribution \(f_0\) can be estimated empirically.
The following step entails deconvolving the standard normal from the estimated conditional Gaussian mixture for each hypothesis. 

Given the posterior mixture weight $w_{i,k}$ from Equation \eqref{eq:mixture_weight} and conditional mean and variance $\widehat{\mu}_{z|\mathbf{x}, k}^{(-i)}$ and $\big(\widehat{\sigma}_{z|\mathbf{x}, k}^{(-i)}\big)^2$ from Equations \eqref{eq:cond_mean} and \eqref{eq:cond_var}, the estimated conditional mixture for $z$ given $\boldsymbol{x}=\boldsymbol{x}_i$ is 
\begin{equation}
\widehat{f}(z|\boldsymbol{x}_i) = \sum_{k=1}^K \widehat{w}_{i,k} \cdot \mathcal{N} \Big(z \,;\, \widehat{\mu}_{z|\boldsymbol{x}, k}^{(-i)},\, \big(\widehat{\sigma}_{z|\boldsymbol{x}, k}^{(-i)}\big)^2 \Big).
\end{equation}

Because $f_1(z|\boldsymbol{x}_i)\ge 0,$ to obtain a conservative estimate of $\pi_0(\boldsymbol{x}_i)$ is mathematically equivalent to finding the largest $\pi_0(\boldsymbol{x}_i)$ such that
\[
\pi_0(\boldsymbol{x}_i)\,f_0(z)\;\le\; \widehat{f}(z|\mathbf{x}_i),\qquad \forall z\in\mathbb{R}.
\]

Since $f_0(z)>0$ for all $z\in\mathbb{R}$, the maximal feasible value is
\[
\;\pi_0^{\max}(\boldsymbol{x}_i) \;=\; \min\left\{1,\inf_{z\in\mathbb{R}}\frac{\widehat{f}(z| \boldsymbol{x}_i)}{f_0(z)}\right\}.\;
\]

When all Gaussian components in $\widehat f(z| \boldsymbol{x}_i)$ have variances smaller than $1$, we have
\(
\pi_0^{\max}(\mathbf{x}_i)=0.
\)
In contrast, if $\widehat f(z| \boldsymbol{x}_i)$ contains at least one Gaussian component with variance greater than $1$, then $\pi_0^{\max}(\boldsymbol{x}_i)$ is strictly positive and can be obtained by numerically solving the defining optimization problem; see Supplementary Section~S2 for a proof.

Note that underestimating $\pi_0^{\max}(\boldsymbol{x}_i)$ can inflate Type~I error. This issue is particularly acute when the null proportion $\pi_0(\boldsymbol{x}_i)$ is incorrectly estimated to be $0,$ because the corresponding estimated lfdr for the $i$th observation will also collapse to $0$. A practical approach to obtain a conservative estimate of $\pi_0(\mathbf{x}_i)$ is to enforce that the largest variance in the fitted Gaussian mixture exceeds $1$; however, this constraint may compromise the overall fit of the mixture model. In addition, numerically solving for $\pi_0^{\max}$ can be unstable, especially when the minimizing value occurs at extreme (large-magnitude) values of $z$. Therefore, we adopt a simulation-based strategy to conservatively estimate $\widehat{\pi}_0(\boldsymbol{x}_i),$ mitigating the numerical instability in estimating $f(z| \boldsymbol{x}_i)$. For each $H_i,$ we generate $B$ samples $\{y_{ib}\}_{b=1}^B$ from $\widehat{f}(z|\boldsymbol{x}_i).$ 
Specifically, we generate a component label vector $\boldsymbol{c}_i = (c_{i1}, c_{i2}, \ldots, c_{iB})$ by independently sampling each $c_{ib}$ from a categorical distribution with probability vector $\widehat{\boldsymbol{w}}_{i} = \big( \widehat{w}_{i,1}, \widehat{w}_{i,2}, \ldots, \widehat{w}_{i,K} \big),$ such that $\mathrm{Pr}(c_{ib} = k) = \widehat{w}_{i,k}$. 
Conditional on the sampled component label $c_{ib}=k$, we then draw 
  \(
  y_{ib}|c_{ib}=k \sim \mathcal{N} \big(\widehat{\mu}_{z| \boldsymbol{x}_i,k}^{(-i)},\, \big(\widehat{\sigma}_{z| \boldsymbol{x}_i,k}^{(-i)}\big)^2\big).
  \)
We treat $\{y_{ib}\}_{b=1}^B$ as coming from a two-component mixture with a known component
$\mathcal{N}(0,1)$ (theoretical null) and an unknown component to be estimated, as shown in Equation \eqref{eq:decompose}. Using the method of \citet{PatraSen16}, implemented in the \texttt{admix\_estim} function of the \texttt{admix} R package \citep{admix}, we estimate the null proportion as $\widehat{\pi}_0(\boldsymbol{x}_i).$ By construction, the simulation-based estimator is more conservative than direct numerical computation of \(\pi_0^{\max}\); see Supplementary Section~S3 for details.

\subsubsection{Local false discovery rate estimation}
The conditional local false discovery rate for each hypothesis $H_i$ can be computed as
\begin{equation}
\widehat{\text{clfdr}}_i = \frac{\widehat{\pi}_0(\boldsymbol{x}_i) \cdot \mathcal{N}(z_i \, | \, 0, 1)}{\sum_{k=1}^K \widehat{w}_{i,k} \cdot \mathcal{N}\left( z_i \, | \, \widehat{\mu}_{z|\mathbf{x}, k}^{(-i)}, \big(\widehat{\sigma}_{z|\mathbf{x}, k}^{(-i)}\big)^2 \right)}.
\end{equation}
Finally, we apply a selection procedure based on the estimated $\widehat{\text{clfdr}}_i$ values. First, we sort the $\widehat{\text{clfdr}}_i$ values across the $m$ hypotheses in ascending order, $\widehat{\text{clfdr}}_{(1)} \leq \cdots \leq \widehat{\text{clfdr}}_{(m)},$ and define the number of rejections $L$ as:

\begin{equation}
L = \max \left\{ l \in \{1, \dots, m\} \,:\, \frac{1}{l} \sum_{i=1}^{l} \widehat{\text{clfdr}}_{(i)} \leq q\right\},
\end{equation}
where $q$ is the desired FDR level (e.g., $q = 0.05$ or $0.10$). The corresponding $L$ hypotheses are selected as discoveries, and no hypotheses are rejected if $\widehat{\text{clfdr}}_{(1)} > q.$
We provide an overview of these steps in Algorithm \ref{alg:alg1}.

\begin{algorithm}[htbp]
\centering
\begingroup
\small
\setlength{\textfloatsep}{8pt plus 2pt minus 2pt}

\caption{Conditional hypothesis testing using Auxiliary Information
(\textbf{chai})}
\label{alg:alg1}

\begin{algorithmic}
\State Fit a GMM to $\{(z_i,\boldsymbol{x}_i):i=1,\ldots,m\}$ and select the number of components $K$ by BIC.

\For{each hypothesis $i=1,\ldots,m$}
    \For{each mixture component $k=1,\ldots,K$}
        \State Compute
        $\widehat{w}_{i,k}$,
        $\widehat{\mu}_{z|\boldsymbol{x},k}^{(-i)}$, and
        $\bigl(\widehat{\sigma}_{z|\boldsymbol{x},k}^{(-i)}\bigr)^2$
        for the approximate LOO estimator
        $\widehat f(z|\boldsymbol{x}_i)$.
    \EndFor

    \State Draw component labels
    $\boldsymbol c_i=\{c_{ib}\}_{b=1}^B$
    from $\widehat{\boldsymbol{w}}_i$.

    \State Draw observations 
    $\boldsymbol y_i=\{y_{ib}\}_{b=1}^B$
    conditional on $\boldsymbol c_i$.

    \State Evaluate
    $\widehat f(z_i|\boldsymbol{x}_i)$.

    \State Estimate
    $\widehat\pi_0(\boldsymbol{x}_i)$
    from $\boldsymbol y_i$ using \cite{PatraSen16}.

    \State Compute $\widehat{\operatorname{clfdr}}_i$.
\EndFor

\State Sort the $\widehat{\operatorname{clfdr}}_i$ values in ascending order, identify the largest $L$ such that $\frac{1}{L}\sum_{i=1}^{L}\widehat{\operatorname{clfdr}}_{(i)}\le q$.

\State Reject the $L$ hypotheses with the smallest
$\widehat{\operatorname{clfdr}}_i$ values; reject none if no such $L$ exists.

\end{algorithmic}
\endgroup
\end{algorithm}

\section{Simulation studies} 
\label{sec:simulationStudies}

We evaluated \textbf{chai} against AdaPT \citep{lei2018adapt}, AdaPT-GMM \citep{chao2021adapt}, FDRreg \citep{scott2015false}, OrderShapeEM \citep{cao2022optimal}, IHW \citep{ignatiadis2016}, and the BH \citep{BH1995} procedure in simulation settings with $z$-statistics and either univariate or two-dimensional auxiliary information, whose ability to distinguish null from non-null hypotheses ranged from weak to strong. Performance was assessed in terms of the average number of rejections, FDP, and power across 100 replicates.
We varied the target FDR level from $q = 0.01$ to $0.10$ in increments of $0.01$. 
Implementation details for competing methods are provided in Supplementary Section~S4, and additional simulation settings are presented in the Supplementary Simulations section.

\subsection{One-dimensional side information} 
\textbf{Generation of z-statistics.} 
We generated $1{,}000$ hypotheses from a three-component Gaussian
mixture, with $950$ null hypotheses and two alternative groups of size
$25$ each. For the null hypotheses, $i=1,\ldots,950$, we generated
$z_i\sim\mathcal{N}(0,1)$ and
$x_i\sim\mathcal{N}(m_0,1)$. For the first alternative group,
$i=951,\ldots,975$, we generated
$z_i\sim\mathcal{N}(2,0.5^2)$ and
$x_i\sim\mathcal{N}\{m_0+a(m_1-m_0),1\}$. For the second alternative
group, $i=976,\ldots,1000$, we generated
$z_i\sim\mathcal{N}(-2,0.5^2)$ and
$x_i\sim\mathcal{N}\{m_0+a(m_2-m_0),1\}$. We set
$m_0=0$, $m_1=2$, $m_2=-4$, and
$a\in\{0,0.5,1,1.5,2\}$.

The parameter $a$ controls the separation between the covariate distributions of the null and alternative groups: $a = 0$ corresponds to uninformative side information, whereas larger $a$ values increase the separation between groups and provide more informative covariates. This design produces a nonlinear, direction-dependent
association between $z$ and $x$, and allows us to evaluate the sensitivity of each method to the informativeness of the side information.

    \begin{table}[ht]
        \centering
        \small
        \setlength{\tabcolsep}{4pt}
        \renewcommand{\arraystretch}{0.65}
        \caption{Performance comparison for Simulation 1. FDP and power were calculated across 100 replicates for the setting with $a = 1$ and $q = 0.05$. }

        \begin{tabular}{lccc}
        \toprule
        \textbf{Method} & \textbf{\# selections} & \textbf{FDP} & \textbf{Power} \\
        \midrule
        \textbf{chai} & 30.4 & 0.041 & 0.580 \\
        AdaPT-GLM & 13.9 & 0.031 & 0.260 \\
        AdaPT-GMM-$z$ & 4.6 & 0.031 & 0.087 \\
        AdaPT-GMM-$p$ & 6.3 & 0.036 & 0.117\\
        FDRreg & 0.07 & 0.050 & 0.0002\\
        OrderShapeEM & 12.7 & 0.044 & 0.233 \\
        IHW & 0.03 & 0.030 & 0 \\
        BH & 0.03 & 0.030 & 0 \\
        \bottomrule
        \end{tabular}
        \label{tab:simulation_1}
    \end{table}
    
Table \ref{tab:simulation_1} shows that \textbf{chai} achieved the highest power among methods with controlled FDP, with an average of 30.4 rejections, power of 0.580, and mean FDP well controlled at 0.041. AdaPT-GLM and OrderShapeEM both made a moderate number of discoveries (13.9 and 12.7, respectively), but their corresponding powers were only 0.260 and 0.233, respectively. Both AdaPT-GMM variants controlled FDP but exhibited relatively low power: the $z$-based implementation yielded 4.6 discoveries with a power of 0.087, while the $p$-based implementation yielded 6.3 discoveries with a power of 0.117. FDRreg, IHW and the baseline BH procedure made few discoveries.

\begin{figure*}[!b]
  \centering
  \includegraphics[width=\textwidth]{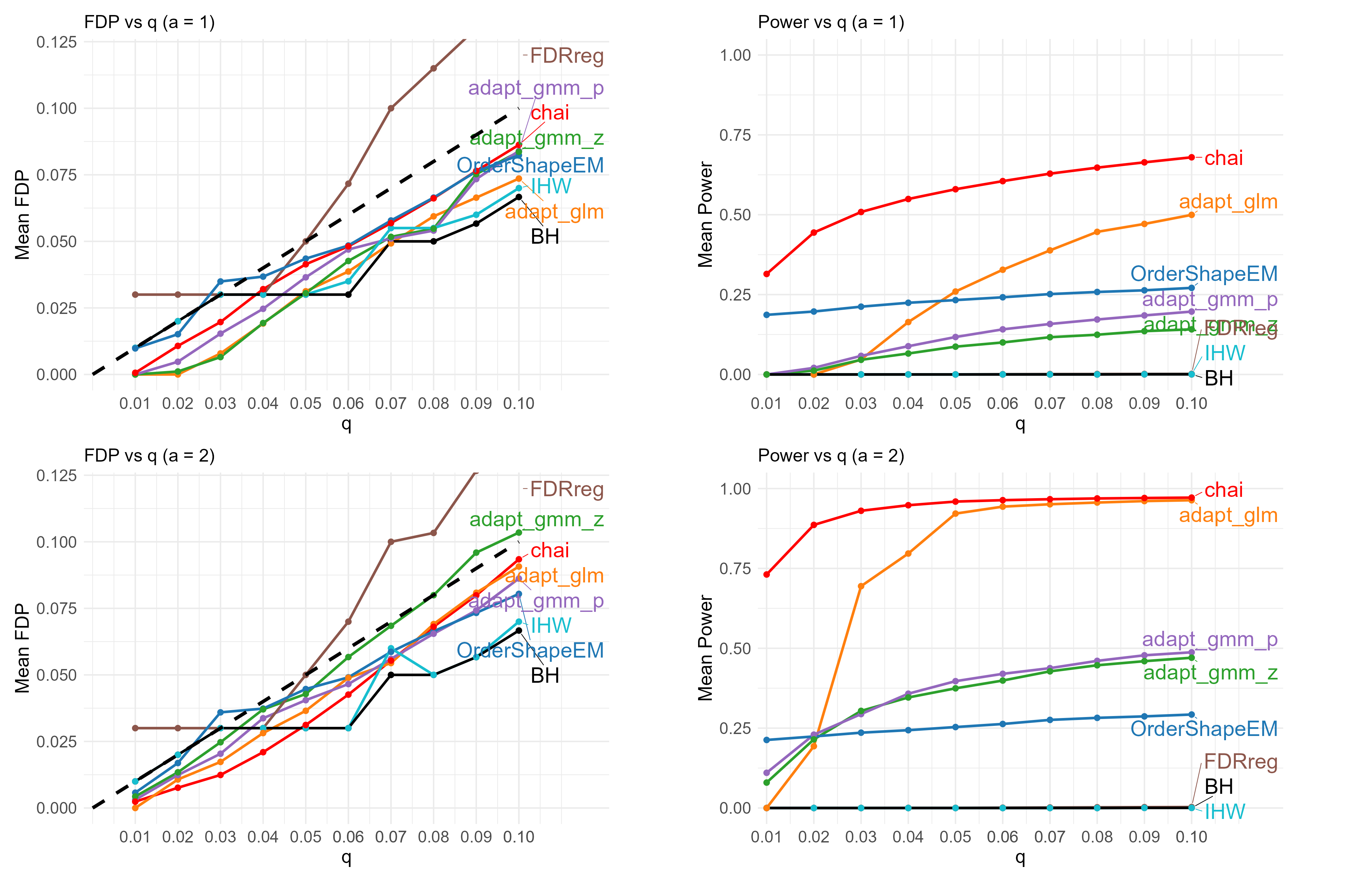}
  \vspace{-0.8em}
  \caption{Simulation 1: Average FDP and power of each method versus
    target FDR levels, with the informativeness parameter fixed at
    $a = 1$ and $a = 2$. To better visualize FDP control, the
    $y$-axis of the FDP plots is capped at $0.12$. The lines for
    FDRreg that exceed this limit are not shown.}
  \label{fig:Sim1_fixa_sub}
\end{figure*}

Figure~\ref{fig:Sim1_fixa_sub} summarizes the results at two representative informativeness levels, $a=1$ and $a=2$.
It shows that, across these settings, \textbf{chai} achieves the best power while maintaining FDP control at each target $q$ level. AdaPT-GLM became more competitive at $a = 2$ but remained less powerful, whereas AdaPT-GMM-$z$, AdaPT-GMM-$p$, IHW, and BH were generally conservative. FDRreg showed substantial FDP inflation in some settings. Results over the full grid of $a\in\{0,0.5,1,1.5,2\}$ are provided in Supplementary Figure~S5.

To further examine how increasing covariate informativeness affects each procedure, we fixed the target FDR level at $q \in \{0.01, 0.05, 0.10\}$ and varied $a$ (Supplementary Figure~S6). Across all three $q$ levels, \textbf{chai} showed a clear monotone gain in power as $a$ increased, while its empirical FDP remained below the target line once the side information became informative. In contrast, several competing methods exhibited either limited power gains or less stable FDP behavior across $a$ values, highlighting the advantage of \textbf{chai} in leveraging increasingly informative side information.
    
\noindent\textbf{Unidirectional signals.}
In addition to the bidirectional signal setting above, we also investigated a unidirectional signal setting with two positive non-null components ($z \sim \mathcal{N}(2,0.5^2)$ and $z \sim \mathcal{N}(3,0.5^2)$). Results from Supplementary Simulation S1 show that several covariate-assisted procedures achieved near-nominal FDP control with high power; \textbf{chai} remained among the top-performing methods and maintained a favorable balance between discoveries and error control. See Supplementary Simulation S1 (Supplementary Table~S1 and Supplementary Figures~S1 and S2) for details.

\subsection{Two-dimensional side information}
We also evaluated \textbf{chai} in two-dimensional side-information settings with both uni- and bi-directional signals. In the bidirectional setting, the auxiliary covariates of non-null hypotheses formed two symmetric clusters corresponding to positive and negative effects, whereas in the unidirectional setting, the two auxiliary covariate means shifted in opposite directions as signal strength increased. Across both settings, \textbf{chai} achieved the highest power while maintaining FDP control. AdaPT-GLM and AdaPT-GMM-$z$ were generally more conservative, whereas other procedures showed either reduced power or inflated FDP in selected settings. Full simulation designs and results are provided in
Supplementary Simulations S2 and S3, including Supplementary Tables~S2 and S3 and Supplementary Figures~S3 and S4.

\subsection{Computational time}
We further compared the computational time of \textbf{chai} with other competing methods under Simulation S2 with 1,000 features, using 10 repeated runs on the same setting (Supplementary Table~S5). As a mixture-model-based method, \textbf{chai} showed competitive computational performance, with a mean fit time of 26.9 seconds, comparable to those of AdaPT-GMM-$z$ (27.5 seconds) and AdaPT-GMM-$p$ (21.5 seconds), and only moderately higher than that of simpler alternatives.

\section{Applications to microbiome datasets}
\label{sec:applications}

To complement these controlled simulations, in which \textbf{chai} showed improved power while maintaining empirical FDP controlled across the settings considered, we next assessed its performance on two microbiome metagenomic whole-genome sequencing (WGS) datasets with distinct sources of auxiliary information. 
For each feature, we computed the $z$-statistic and the corresponding $p$-value by comparing its relative abundance between groups using the Wilcoxon-Mann-Whitney test. 
\subsection{Application to gastrectomy metagenomic data}

We applied \textbf{chai}, along with the competing methods evaluated in the simulation studies, to a curated gut microbiome dataset comparing 42 individuals with a history of gastrectomy with 54 healthy controls \citep{erawijantari2020influence, muller2022gut}. In addition to the microbiome data preprocessing described in \citet{muller2022gut}, we removed low-prevalence genera by retaining only those present in at least 10\% of subjects, yielding 5,163 genera. 
 
In addition to profiling the gut microbiome, \cite{erawijantari2020influence} independently measured fecal metabolites using capillary electrophoresis time-of-flight mass spectrometry (CE-TOFMS). Because metabolites produced or modified by gut microbes can influence host physiology and host-derived metabolites can shape which microbes thrive in the gut, we used the fecal metabolite profiles as auxiliary information for prioritizing genera in feature selection. Among the metabolites detected in at least 50\% of participants, we selected the 50 most abundant, and computed the genus-specific canonical correlations as our auxiliary covariate $\mathbf{X}$.

\begin{figure}[!h]
\centering
\includegraphics[width=\linewidth]{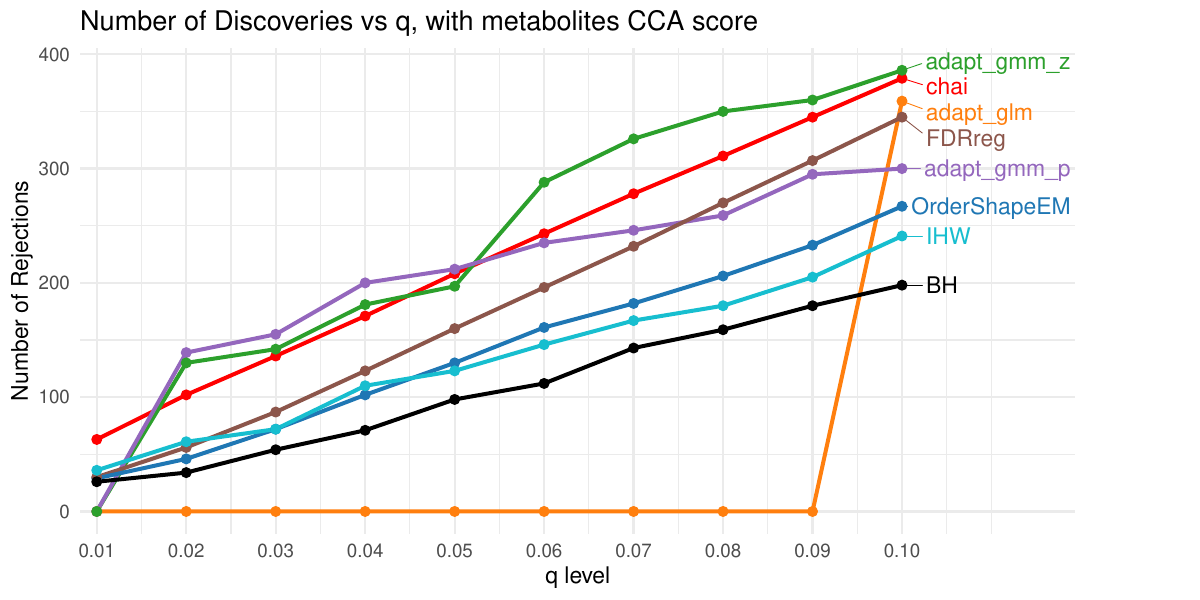}
\caption{Number of rejections across target FDR levels for the 
gastrectomy dataset using canonical correlation as side information.}
\label{fig:gastrectomyNumRejections}
\end{figure}

Figure~\ref{fig:gastrectomyNumRejections} presents the number of rejected hypotheses across levels of $q.$
The number of rejections increases with the target level $q$ for all procedures. In this setting, \textbf{chai} ranked second only to AdaPT-GMM-$z$ in total discoveries, while maintaining a smooth, monotone increase across $q$. AdaPT-GMM-$p$ made more discoveries than AdaPT-GMM-$z$ at smaller levels of $q$, but its performance plateaued at larger $q$. AdaPT-GLM produced no rejections until $q=0.10$, at which point the number of rejections increased abruptly. FDRreg exhibited a pattern broadly similar to \textbf{chai}, but was more conservative. OrderShapeEM and IHW provided only a modest improvement relative to the BH procedure. 

\begin{figure}[!t]
\centering
\includegraphics[width=\linewidth]{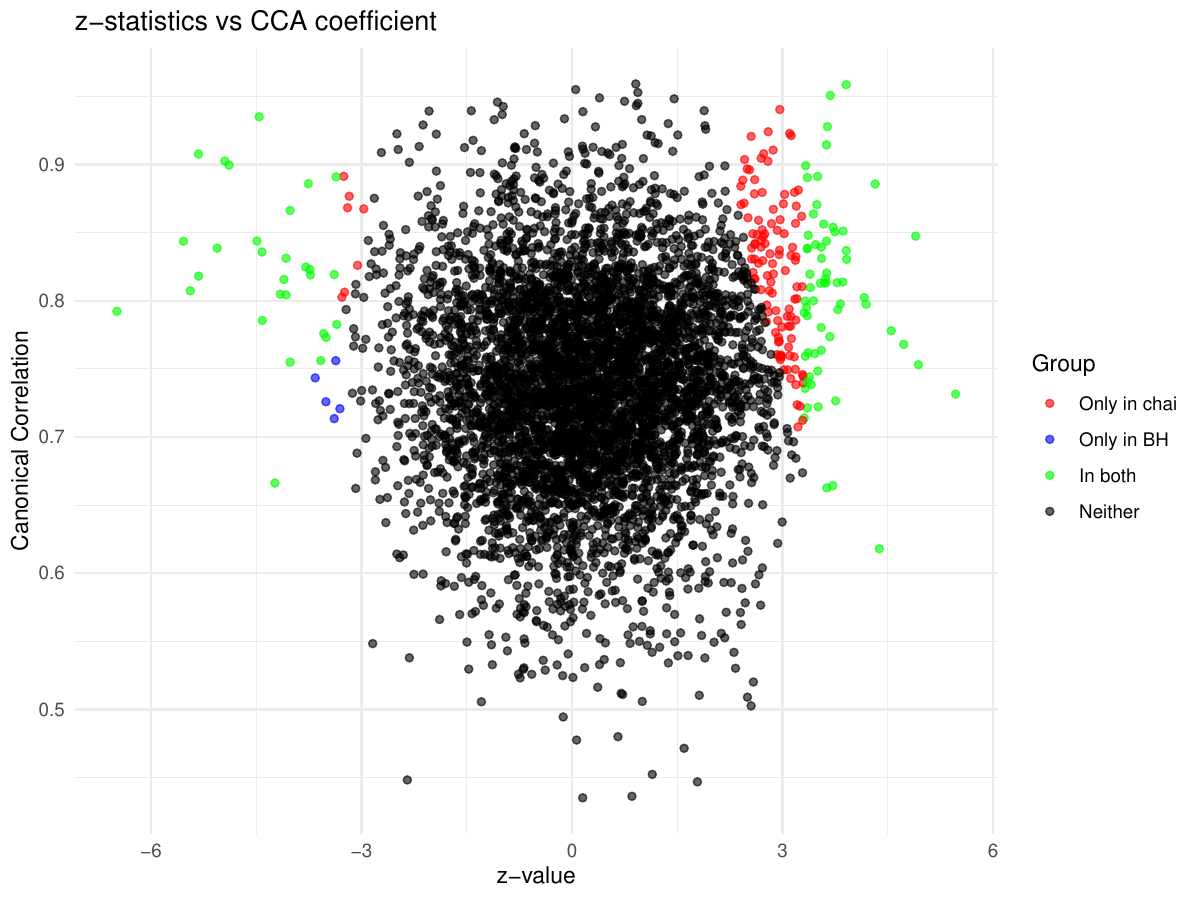}
\caption{Scatter plot of canonical correlation versus $z$-statistic 
for the gastrectomy dataset, colored by selection status.}
\label{fig:gastrectomyScatter}
\end{figure}

To further investigate how the auxiliary information contributes to the feature selection, we plotted the $z$-statistics against the canonical correlation values and colored each point by whether it was discovered by \textbf{chai} or BH (Figure \ref{fig:gastrectomyScatter}). Green points, selected by both \textbf{chai} and BH, concentrated toward the outer boundary as expected. Red points, missed by BH but selected by \textbf{chai}, were located near the BH rejection region and appeared to exhibit relatively high canonical correlation values. This pattern suggested that the canonical correlation guided the discovery of additional signal, helping \textbf{chai} make additional biologically plausible rejections.

Previous work on the incorporation of side information for FDR control of RNA-seq data, including IHW and ZAP \citep{leung2022}, considered normalized counts as auxiliary information. 
For completeness, results using log-transformed normalized genus-level counts as the side information are provided in Supplementary Figure~S7, which broadly follow a similar pattern to the results using the canonical correlation as side information. The \textbf{chai} method, overall, consistently produced a stable increase in discoveries as $q$ increased. Across both the log count and CCA side information settings, AdaPT-GLM failed to make any rejections at $q$ levels below $0.07$ (for log-transformed normalized counts) or $0.10,$ indicating conservative behavior, and even beyond these thresholds its number of rejections remained lower than that of \textbf{chai}. The performance of IHW and OrderShapeEM was less favorable, as these methods yielded only slightly more discoveries than the baseline BH procedure.

\subsection{Application to schizophrenia metagenomic data} 

We next analyzed fecal metagenomic data from the schizophrenia study of \citet{zhu2020metagenome}, which included 90 patients experiencing either a first episode of schizophrenia or an acute relapse and 81 healthy controls. Our aim was to identify gut microbial species associated with schizophrenia with metabolic pathway profiles as auxiliary information and compare them with those reported in the original study. 
For our analysis, we used the curated dataset available in the \texttt{curatedMetagenomicData} R package \citep{curated}, extracting species and pathway abundance tables as in \cite{zhu2020metagenome}.

We derived the side information by summing pathway abundances across all samples and normalizing the pathway abundance for each species. 

We used an autoencoder (AE) with a five-dimensional latent space, encoder hidden layers of 256, 128, and 64 units, and a decoder with these layer widths in reverse order.
We split the taxa into training (90\%) and validation (10\%) sets and trained the AE with dropout, $\ell_2$ regularization, early stopping, and a learning-rate schedule that reduced the rate when performance plateaued. We then applied the trained encoder to all $323$ species to obtain $\mathbf{X}_{\mathrm{AE}} \in \mathbb{R}^{323 \times 5}$. As a reconstruction diagnostic, the AE yielded a lower mean squared error than five-component principal component analysis (PCA).

\begin{figure}
        \centering
        \includegraphics[width=0.8\linewidth]{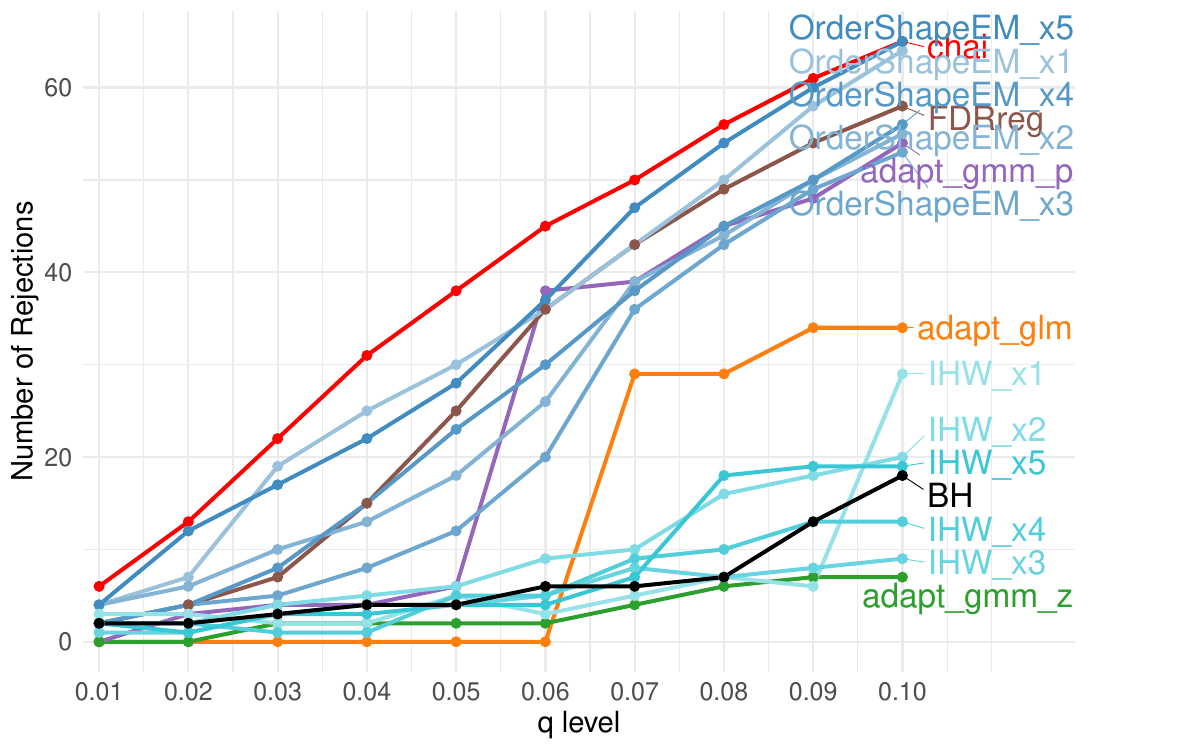}
        \vspace{-0.8em}
        \caption{Schizophrenia: Number of rejections across target FDR levels using Wilcoxon $z$-statistics and AE-derived side information.}
        \label{fig:Schizophrenia}
    \end{figure}

Figure \ref{fig:Schizophrenia} and Supplementary Table~S6 summarize the number of rejections made by different methods across a range of target $q$ levels with $\mathbf{X}_{\mathrm{AE}}.$ At a stringent error-control level $q = 0.01$, \textbf{chai} detected 6 species, showing moderate sensitivity under high stringency, while FDRreg selected 2, OrderShapeEM variants identified between 2 and 4 discoveries, and IHW variants found 1 to 3. AdaPT-based methods failed to find any rejections at this level. 
At $q=0.05$, \textbf{chai} again made the most discoveries (38). FDRreg yielded 25, within the range for OrderShapeEM across the first five AE covariates (12--30), while IHW (4--6) was comparable to BH (4). At $q=0.10$, \textbf{chai} and OrderShapeEM with one of the auxiliary features tied for the most discoveries (65 each), followed by OrderShapeEM with another auxiliary feature (64) and FDRreg (58). AdaPT-GMM-$p$ yielded 54 discoveries, compared with 7 for AdaPT-GMM-$z$ and 34 for AdaPT-GLM. IHW and BH yielded relatively few discoveries. As $q$ increased, the discovery count rose gradually for \textbf{chai} but jumped sharply for FDRreg near $q=0.06$ and for AdaPT-GLM near $q=0.07$. Overall, \textbf{chai} was consistently among the top methods in discoveries, while IHW/BH remained substantially more conservative. 

Among the 38 species identified by \textbf{chai} at $q = 0.05,$ 31 were significantly enriched in schizophrenia patients. Several of the selected species overlap with taxa previously reported by \citet{zhu2020metagenome}. Specifically, we recovered seven key schizophrenia-enriched species, including \textsl{Akkermansia} \textsl{muciniphila}, \textsl{Anaerotruncus} \textsl{colihominis}, \textsl{Cronobacter} \textsl{sakazakii}, \textsl{Alkaliphilus} \textsl{oremlandii}, \textsl{Veillonella} \textsl{parvula}, \textsl{Streptococcus} \textsl{vestibularis}, and \textsl{Bifidobacterium} \textsl{longum}. We also identified several close relatives, such as species in the \textsl{Eubacterium} genus closely related to \textsl{E. siraeum}, and species in the \textsl{Citrobacter} genus related to \textsl{Citrobacter} \textsl{sp. 30\_2}. In addition, multiple species from genera such as \textsl{Melissococcus}, \textsl{Hungatella}, \textsl{Prevotella}, \textsl{Monoglobus}, \textsl{Ruthenibacterium}, and \textsl{Eisenbergiella} were found by \textbf{chai} to be enriched in schizophrenia patients but were not highlighted in the original study, suggesting that \textbf{chai} may capture more subtle microbial shifts associated with the disorder.

\section{Discussion}
\label{sec:discussion}
In this study, we proposed and evaluated \textbf{chai} for leveraging auxiliary information in multiple testing while controlling the FDR.
The \textbf{chai} method balances model flexibility and computational tractability. Although numerically solving for the null proportion can yield a sharp bound and potentially improve power, the simulation-based approach produces a more conservative estimate of the null proportion and therefore provides additional protection against inflated Type I error.

In our simulation experiments, \textbf{chai} generally achieved higher empirical power while maintaining mean FDP near or below the nominal FDR level across the settings considered. Across settings with one- or two-dimensional $\mathbf{X}$ and uni- or bi-directional signals, \textbf{chai} achieved the highest power among the evaluated methods. 
AdaPT-GLM and AdaPT-GMM were among the more competitive alternatives to \textbf{chai}, though performance varied by setting. The two AdaPT variants generally kept empirical FDP near or below the nominal level and performed similarly in unidirectional settings. Both had substantially lower power than \textbf{chai} in bidirectional settings, particularly with multivariate side information. FDRreg generally had low power in bidirectional settings but was more competitive in some unidirectional settings. OrderShapeEM’s performance varied across covariate settings, with elevated FDP in several scenarios.
Overall, our simulation results suggest that \textbf{chai} provides a favorable balance between FDR control and statistical power.

In the gastrectomy application, metabolomic information provided biologically relevant side information for prioritizing microbial genera. Notably, genera selected by \textbf{chai} but missed by BH tended to lie near the BH rejection boundary and exhibit relatively high canonical correlations with metabolite profiles, suggesting that the auxiliary information helped prioritize additional biologically plausible signals. This application illustrates how cross-omics relationships can be incorporated into \textbf{chai} to complement evidence from feature-level association tests.

In the schizophrenia analysis, AE embeddings yielded more discoveries than PCA scores from the same pathway matrix, and both yielded more than random-noise covariates (Supplementary Figure~S8). These results suggest that nonlinear embeddings can better capture features of high-dimensional data that aid species selection under FDR control.

Finally, we note that \textbf{chai} operates on feature-level test statistics $\mathbf{z}$ from user-selected models. 
Microbiome compositionality and phylogenetic relatedness can be accounted for when computing $\mathbf{z}$. For example, our previously developed conditional association test \citep{ShiZhan25} accommodates both through appropriate $\beta$-diversity metrics.

Although originally developed for microbiome data, the framework is readily extensible to other high-dimensional applications in which informative auxiliary information is available.

\section*{Data Availability Statement}

Simulated data were generated by the authors and can be reproduced using the code provided. The two microbiome datasets analyzed in this study are publicly available. 

The R package implementing the proposed approach, \texttt{chai}, is available at \url{https://github.com/ziyiwang726/chai}.
The scripts used for the simulations and real-data analyses are available at \url{https://github.com/ziyiwang726/chai_project}.

\section*{Funding information}
NSF DMS 2310955
\begingroup
\bibliographystyle{abbrvnat}
\bibliography{ref} 
\endgroup

\end{document}